\documentclass[11pt,a4paper]{article}
\usepackage[T1]{fontenc}
\usepackage{lmodern,amsmath,amssymb,amsthm,booktabs}
\usepackage[margin=26mm,top=24mm,bottom=24mm,headheight=15pt,headsep=7mm]{geometry}
\usepackage[hidelinks]{hyperref}
\usepackage{xspace}

\newcommand{\name}{Sugar QUASI\xspace}

\hypersetup{pdftitle={Sugar QUASI: (t+g)-of-n Hash-Based Multisignatures}}
\date{}
\newcommand{\tabletitle}[2]{%
  \refstepcounter{table}\label{#1}%
  \textbf{Table~\thetable.} #2\par\smallskip}
\newcommand{\bits}{\{0,1\}}
\newcommand{\M}{\mathcal M}
\newcommand{\Count}{\mathsf{Count}}
\newcommand{\Pair}{\mathsf{Pair}}
\newcommand{\vk}{\mathsf{vk}}
\newcommand{\Share}{\mathsf{Share}}
\newcommand{\Verify}{\mathsf{Verify}}
\newcommand{\Combine}{\mathsf{Combine}}
\newcommand{\KeyGen}{\mathsf{KeyGen}}
\newcommand{\markpar}[1]{\par\medskip\noindent{\bfseries #1.}\enspace}
\newtheorem{theorem}{Theorem}

\title{\name: $(t+g)$-of-$n$ Hash-Based Multisignatures} 
\author{
Benjamin Marsh, Sei Labs, ben@seinetwork.io \\
Maksym Ioffe, UC Santa Barbara, maksym@ucsb.edu \\
Maja Lie, Sei Labs, maja@seinetwork.io \\
Dahlia Malkhi, UC Santa Barbara, dahliamalkhi@gmail.com \\
Alejandro Ranchal-Pedrosa, Sei Labs, alejandro@seinetwork.io
}

\begin{document}
\maketitle

\begin{abstract}
    We introduce \name, a hash-based $(t{+}g)$-of-$n$ multisignature scheme in which each party authenticates a short independently salted digest of the message. Although an individual share may verify against several messages, the probability that a valid multisignature misrepresents $g$ or more honest voters is negligible. Consequently, in the presence of at most $t$ corrupt voters, any $t{+}g$ contributions suffice to establish that at least one honest party signed the certified message. Unlike previous QUASI constructions, \name requires neither pre-validation of the message nor quorum intersection to provide this guarantee. We establish security in the classical random oracle under adaptive signing requests, and additionally establish agreement for sufficiently intersecting quorums. For 100 voters, with at most 30 corrupt, setting $g=10$ yields 51-byte signature shares and a multisignature of 3,583 bytes for 70 signers.
\end{abstract}


\section{Introduction}\label{sec:intro}
We present \name, a hash-based $(t{+}g)$-of-$n$ multisignature scheme
built from short, individually weak signatures. Each signature
authenticates a short digest of the message and can therefore verify
against other messages. \name bounds this ambiguity across the
multisignature. Among a set $[n]$ of \textit{voters}, at most $t$ of whom are corrupt, the
probability that a valid $(t{+}g)$-multisignature misrepresents $g$ or
more honest voters on a common message they did
not sign is negligible. 

The key idea of \name is for each voter to use an independently salted prehash with a $b$-bit output
and keep its salt secret until it releases its share. The verifier
recovers the implicit salt from the signature, hence the name \name.
Once the salt is revealed, finding a different message with the same
digest as a fixed signed message takes about $2^b$ random-oracle
trials. For a fixed alternate message and a fixed set of $g$
contributors, the collision probability is at most $2^{-gb}$ when
each signing request is chosen before the corresponding voter's salt
is revealed. The security analysis extends this reasoning to adaptive
signing requests and searches over alternate messages.

More specifically, for a search over $Q$ candidate messages, a union bound over messages
and contributor sets gives a rough upper bound of
$Q\binom{n}{g}2^{-gb}$ on the probability that a valid multisignature
misrepresents at least $g$ honest contributors as having signed the
same message. For a target probability of $2^{{-}128}$, this yields an
estimated digest length of
$b \approx \log_2(n/g) + (128+\log_2 Q)/g$ bits per voter.
Section~\ref{sec:parameters} gives concrete values for realistic
system parameters.

While \name does not rely on quorum intersection, it is particularly suited to consensus protocols. Suppose $n>3t$ and consider two voting quorums of size $q=n{-}t$. Provided $2q{-}n{-}t\geq g$, \name multisignatures guarantee uniqueness, except with negligible probability.

\subsection{Background: QUASI}

QUASI is a family of hash-based multisignature protocols~\cite{quasi,det}. At a high level, a group of voters jointly sign a message by having each voter contribute only a small signature-share, whose security on its own is weak. A share for one message may also verify for several other messages. However, a collection of shares by a threshold of voters, as a whole, strongly certifies the message. We refer to this property as \textit{uniqueness}.
For example, suppose a blockchain committee is voting on a block at a given height. A corrupt proposer may send different blocks to different voters. Uniqueness rules out the possibility of certifying two different blocks for that height.

In the original QUASI constructions, uniqueness follows
from a coding-theoretic argument. Each voter $i$ is assigned a
small set of coordinates of the codeword $C(M)$ to authenticate.
An individual share for $M$ (say by $i$) may also verify for $M^\star$ if $C(M)$ and
$C(M^\star)$ agree on those coordinates. However, if the code
has length $\hat{m}$ and minimum distance $D_{\min}$, any two
distinct codewords agree on at most $\hat{m}-D_{\min}$ coordinates.
Thus, honest shares covering at least $\hat{m}-D_{\min}+1$
distinct coordinates uniquely determine the authenticated codeword.

For example, consider the code obtained by evaluating polynomials of degree at most nine at 100 distinct points $\xi_1,\ldots,\xi_{100}$ over a field of size at least 100. Assigning a single evaluation point to each party, any ten distinct evaluations uniquely determine a polynomial. 

However, QUASI uniqueness guarantee does not provide multisignature security. Suppose that at most 30 of the 100 voters are corrupt. Any set of 40 distinct voters then contains at least ten honest voters. Although their ten evaluations uniquely determine a polynomial, it is possible that \emph{none} of the 40 voters received this polynomial to sign. To see this, suppose a proposer
wishes to certify $p^\star$ and gives voter $i$ the polynomial
\[
    p_i(X)=p^\star(X)+a_i(X-\xi_i),\qquad a_i\ne 0.
\]
Clearly, $p_i\ne p^\star$ for every $i$. However, $p_i(\xi_i)=p^\star(\xi_i)$, which is precisely the value that voter $i$ signs. Thus, we can verify every share against $p^\star$ without the proposer ever having sent $p^\star$ to a voter.
Thus, each voter $i$ might be \textit{misrepresented} as authenticating $p^{\star}$, which it did not intend to sign. 

This is where the \emph{pre-validation assumption} of the original QUASI constructions comes in. If the honest voters are given the same polynomial to begin with, then ten of their evaluations uniquely determine \emph{that} polynomial. In the blockchain example, knowing the height at which we are voting tells us nothing about whether we have all received the same block.

\subsection{Multisignature Security without Pre-Validation}

\name removes the pre-validation assumption and provides a full-fledged multisignature guarantee.
To achieve this, it replaces $\xi_i$ with a private $b$-bit hash $H_i(M)$, making the signed-word itself unknown to the proposer until the voter has fixed its message. Once the proposer receives a share, it can search for a different message for which the share verifies. However, the proposer can no longer change the message it gave that voter. It must now find a \emph{common} message for which sufficiently many of the shares verify.

Returning to our previous example, suppose that, except with negligible probability, a valid certificate misrepresents at most nine honest votes. 
Then, of \emph{any} ten honest voters listed in the multisignature, at least one must have signed the certified message. Then any 40 distinct voters suffice to guarantee at least one genuine honest certificate, since
\[
 \underbrace{40}_{\text{listed voters}}
 -\underbrace{30}_{\text{possible corruptions}}
 -\underbrace{9}_{\text{possible misrepresentations}}
 =\underbrace{1}_{\text{genuine honest vote}}.
\]

In the presence of at most $t$ corrupt parties, \name bounds the probability that a valid multisignature misrepresents $g$ or more honest parties. A multisignature from any $t{+}g$ distinct parties therefore guarantees at least one genuine honest signer with overwhelming probability. Each additional signer increases this lower bound by one. 

This guarantee applies to any set of signers and requires no intersection between different signing sets. Indeed, two disjoint sets of 40 parties in our example may legitimately produce valid multisignatures on different messages. In consensus protocols, we may additionally require agreement, i.e., two conflicting messages cannot be certified in the same context. This requires an appropriate intersection between signing sets. 

Suppose we now require 70 of the 100 voters to form a quorum. Any two quorums $S$ and $S'$ have at least $70+70{-}100=40$ voters in common. In particular, at least ten of these voters are honest. Since an honest voter signs only once in a given context, accepting two conflicting certificates requires a word match at each of these ten voters, unless word authentication fails. Theorem~\ref{thm:agree} bounds the probability of this event, establishing agreement in addition to the multisignature guarantee.

The rest of this short paper is organized as follows.
We first describe \name in Section~\ref{sec:construction}, then we prove the security guarantees in Section~\ref{sec:security}. We instantiate concrete parameters and costs in Section~\ref{sec:parameters}. We conclude with a short discussion and future directions in Section~\ref{sec:discussion}.  

\section{\name}\label{sec:construction} 

The idea behind \name is to use a confidential \textit{prehash}. Each voter compresses its message to a short signing word using a secret prehash key and signs the resulting word using a hash-based signature.

Fix a set of voters $[n]$, a parameter $g$ and a finite space $\M$ of canonically encoded messages. We denote by $H_i$ a $b$-bit random oracle and by $L_i$ a $\lambda$-bit commitment hash. We separate the domains by function, context and voter, and from those of the one-time signature scheme.

\markpar{Word signatures}

We employ a hash-based word signing substrate supporting API methods $\mathsf{Gen}_{\scriptscriptstyle\mathrm{HBS}}$, $\mathsf{Sign_{\scriptscriptstyle\mathrm{HBS}}}()$ and $\mathsf{Verify_{\scriptscriptstyle\mathrm{HBS}}}()$.  
For $(sk_i,K_i)\gets\mathsf{Gen_{\scriptscriptstyle\mathrm{HBS}}}()$, we require
\[
 \mathsf{Recover_{\scriptscriptstyle\mathrm{HBS}}}(w,\mathsf{Sign}(sk_i,w))=K_i
 \qquad\text{for all }w\in\bits^b.
\]
Here $\mathsf{Recover_{\scriptscriptstyle\mathrm{HBS}}}$ is public and deterministic and returns a candidate key or $\bot$. We may include compression in key generation and recovery so that $K_i=P_i(\mathsf{pk}_i)$. Winternitz signatures~\cite{wots} and constant-sum variants~\cite{cs} admit key recovery (see, e.g., \cite[Alg.~6]{rfc}). They employ a hash-chain per input symbol, and the collection $K_i$ of tails is used for verification. All the tails may be derived from a signature by following values to the tail of the chains. Therefore, If we publish only a commitment to $K_i$ and keep $K_i$ hidden until voter $i$ signs, we can use $K_i$ itself as a hidden salt of $H_i$. 
A verifier can recover the verification key $K_i$ from a word and its signature, and use $K_i$ to verify both.

\markpar{$\KeyGen(i)$}
Voter $i$ samples $(sk_i,K_i)\gets\mathsf{Gen_{\scriptscriptstyle\mathrm{HBS}}}(1^\kappa)$ independently, registers $\vk_i=L_i(K_i)$ and initializes its private state $\mathsf{st}_i=(sk_i,K_i,\bot)$.

\markpar{$\Share(\mathsf{st}_i,M_i)$}
On its first request, voter $i$ computes
\[
 w_i=H_i(K_i,M_i),\qquad \tau_i=\mathsf{Sign_{\scriptscriptstyle\mathrm{HBS}}}(sk_i,w_i),\qquad
 \sigma_i=(w_i,\tau_i).
\]
It replaces $\bot$ in $\mathsf{st}_i$ by $(M_i,\sigma_i)$ before returning $\sigma_i$. It returns the stored share for subsequent requests on $M_i$ and $\bot$ for any other message.

\textbf{Remark:} The share $\sigma_i$ reveals $K_i$. The verifier checks $L_i(K_i)$ against the commitment made at registration and verifies $\tau_i$ on $H_i(K_i,M)$ under $K_i$. 
Suppose the proposer now finds $M^\star\ne M_i$ such that $H_i(K_i,M^\star)=w_i$. The same share verifies for both messages. This gives the proposer no information about whether the two messages also prehash to the same word for voter $j$. In fact, if the pair is fixed before any query to
$H_j(K_j,\cdot)$, then by independence and uniformity of the random oracles $\Pr[H_j(K_j,M_i)=H_j(K_j,M^\star)]=2^{-b}$. The difficulty arises even when the proposer chooses the messages adaptively.

\markpar{$\mathsf{VerifyShare}(i,\vk_i,M,\sigma_i)$}
Parse $\sigma_i=(w,\tau)$ and compute $K'=\mathsf{Recover_{\scriptscriptstyle\mathrm{HBS}}}(w,\tau)$. Reject malformed inputs and $K'=\bot$. Otherwise accept if and only if
\[
 L_i(K')=\vk_i ; \qquad H_i(K',M)=w ; \qquad \mathsf{Verify_{\scriptscriptstyle\mathrm{HBS}}}(K', \sigma_i)=1.
\]

\markpar{$\Combine(M,\mathcal{S})$}
Discard exact duplicates from the collection $\mathcal{S}$ of indexed shares $(i,\sigma_i)$. Return $\bot$ for unregistered indices, conflicting shares at one index, a failed share check on $M$ or fewer than $q$ distinct voters. Otherwise return $\Sigma$ consisting of their bitmap and the shares in increasing order of index.

\markpar{$\Verify(M,\Sigma)$}
Check lengths and padding, and require exactly one share in index order for each set bit. For the indicated set $S$, accept a well-formed certificate if and only if $|S|\ge q$ and $\mathsf{VerifyShare}(i,\vk_i,M,\sigma_i)$ accepts for all $i\in S$.

\noindent For an honest share, recovery gives $K'=K_i$, so both checks hold on $M_i$. Both variants use the same certificate format with their respective share verification procedures.

\subsection{Security and validity}

In a setting of voters indexed by $[n]$ of which up to $t$ may be corrupt, and a parameter $g$ of the construction, a $((t{+}g), n)$-QUASI multisignature scheme provides the security and validity guarantees below.

\emph{\textbf{Misrepresenting a signature: }} Security is defined to prevent signature \emph{misrepresentations}. The adversary has access to the signing oracle which is allowed to make $\Share(\mathsf{st}_i, M)$  request on any $M$. Misrepresent corresponds to successfully using $\Share(\mathsf{st}_i, M)$ for some other statement $M^*$. 

An adversary can use misrepresentations to reach one of the two possible bad outcomes: $\Count_g$ and $\Pair_g$. The goal of $\Count_g$ is to use some collection of shares by $g$ honest parties and misrepresent them for a specific $M^*$. The goal of $\Pair_g$ is to use two collections of shares, one of size $g_1$ and another $g_2$, where $g = g_1+g_2$, the former misrepresented for $M^{*}$ and the latter for $M^{**}$; $\Count_g$ corresponds to the case $g_2=0$.  

\emph{\textbf{Security against $\Count_g$: }}
Consider any set $P^{*}$ of shares from honest voters that the
adversary misrepresents as shares on $M^\star$. None of these
voters was queried on $M^\star$. Then $|P^\star|<g$, except with
negligible probability.

\emph{\textbf{Security against $\Pair_g$: }} 
Consider any set $P^{*}$ of shares from honest voters that the adversary misrepresents as shares on either $M^\star$ or $M^{\star\star}$. Each voter was not queried on the message attributed to its share.
Then $|P^\star|<g$, except with negligible probability.

\emph{\textbf{Correctness: }} 
For a collection of $t{+}g$ shares provided by honest voters on $M$: \[
\Pr[
\mathsf{Verify}(M,\Sigma)=1
| \ 
 \forall i\in[t{+}g], \ \Sigma\leftarrow\mathsf{Combine}(\{M_i, (i,\sigma_i)\}_{i=1}^{t +g}) ] = 1 ~.\]


\section{Security Analysis}\label{sec:security}

\subsection{Intuition}\label{sec:intuition}

We want to bound the probability that the adversary finds a message $D$ and
$g$ honest voters whose shares verify on $D$ although none of them signed
$D$. This is the event $\Count_g$ defined below.

We set aside two events. In the first, the adversary learns a voter's prehash
key $K_i$ before that voter signs. In the second, it makes the verifier
accept, for an honest voter~$i$, a word that the voter did not sign or a key
other than $K_i$. Both are covered by the assumptions on the word signature
below.

\markpar{Why the keys must be hidden}
Suppose the adversary knew every $K_i$ in advance. It could then evaluate
$H_i(K_i,\cdot)$ before deciding what to send to voter~$i$. Having fixed $D$,
it searches for $M_i\ne D$ with $H_i(K_i,M_i)=H_i(K_i,D)$, which takes about
$2^b$ evaluations. The searches for different voters are independent of one
another. With $b=24$, misrepresenting five voters costs about
$5\cdot 2^{24}\approx 8\times 10^{7}$ evaluations, and each further voter
costs another $2^{24}$. The adversary can therefore misrepresent as many
voters as it needs.

\markpar{The experiment}
Now suppose each $K_i$ stays hidden until voter~$i$ signs. Fix a set $T$ of
$g$ voters and number them $1,\dots,g$ in the order in which they sign. At
step~$i$ the adversary sends voter~$i$ a message $M_i$ of its choice. The
share it receives reveals $K_i$ and the signed word $w_i=H_i(K_i,M_i)$. Every
voter has its own key and its own word.

A message $D\ne M_i$ \emph{survives} step~$i$ if $H_i(K_i,D)=w_i$, since the
share of voter~$i$ then verifies on $D$ as well. After step~$i$ the
\emph{candidate set}
\[
 \mathcal{C}_i=\bigl\{\,D \,\big|\, D\ne M_j \text{ and }
 H_j(K_j,D)=H_j(K_j,M_j) \text{ for } j=1,\dots,i \,\bigr\}
\]
contains the messages on which the shares of the first $i$ voters all verify
although none of these voters signed them. It is the intersection of the
collision sets of $M_1,\dots,M_i$. The adversary wins on $T$ if it exhibits a
member of $\mathcal{C}_g$.

The candidate set shrinks from step to step, but it does not become empty. In
a large message space about one message in $2^{bi}$ belongs to
$\mathcal{C}_i$. The adversary's task is to find a member of
$\mathcal{C}_g$. The bound follows from two observations.
\begin{itemize}
\item \emph{A given $D$ belongs to $\mathcal{C}_g$ with probability at most
$2^{-bg}$.}
When voter~$i$ signs, $K_i$ is still hidden, so the adversary knows nothing
about $H_i(K_i,\cdot)$ when it chooses $M_i$. For $D\ne M_i$ the word
$H_i(K_i,D)$ is therefore uniform and independent of $w_i$ and of everything
the adversary has seen so far. It equals $w_i$ with probability $2^{-b}$.
This holds at every step, the first included, and whatever the adversary
learned from earlier shares. Sending a candidate $D$ itself to the next voter
does not help. That voter then signs $D$, which \emph{burns} the candidate, because a
certificate on $D$ no longer misrepresents this voter.
\item \emph{Each test costs an oracle call.}
Once voter~$i$ has signed, the adversary can test whether a message $D$
survives step~$i$ with one call to $H_i(K_i,D)$, and it can test as many
messages as its time allows. With $Q$ calls it tests at most $Q$ pairs
$(i,D)$.
\end{itemize}

For a \emph{fixed} set $T$ of $g$ voters, a fresh message $D$ survives all of
$T$ with probability at most $2^{-bg}$.
However, the adversary wins if $D$ survives \emph{any} $g$ of the $n$ voters. 
A simple union-bound gives \[
 \Pr[\Count_g]\le Q\binom{n}{g}2^{-bg}~.
\]

We can tighten the bound observing that the each oracle call can test a candidate at one
voter $i$ (hit probability $2^{-b}$), discard $D$ on a miss, and
only on a hit test the remaining $n{-}1$ voters hoping that some $g{-}1$ of them
also match (at most $\binom{n{-}1}{g{-}1}$ choices, each succeeding with
probability $2^{-b(g{-}1)}$).
Formally, every winning $(D,T)$ has a \emph{first} call among the $Q$ queries
that tests $D$ at some voter $i\in T$ (at the latest during verification).
Since each call fixes $D$ and one voter $i$, it can be the first test for at
most $\binom{n{-}1}{g{-}1}$ sets $T$, and before that call none of the $g$ checks
on $T$ has been made yet.
Summing over all $Q$ calls therefore gives
\[
 \Pr[\Count_g]\le Q\binom{n{-}1}{g{-}1}2^{-bg},
\]
in addition to the probabilities of learning a key before signing or breaking
word authentication (formalized as $\epsilon_{\rm hide}$ and $\epsilon_{\rm auth}$
in Section~\ref{sec:sec}).

\subsection{Security model}
\label{sec:sec}
The adversary may adaptively choose the message presented to each honest voter, taking into account the shares it has already received from other voters. 
In particular, we make no pre-validation assumption.

The challenger generates all keys honestly and gives the adversary the roster. The adversary may interleave classical oracle queries, signing requests, corruptions and submissions of certificates for verification. It may construct certificates itself. Each verification is completed before the next request. Corruption reveals the entire state of a voter and is permanent. We denote by $f\le t$ the number
of voters ever corrupted and call the remaining voters \emph{finally honest}.

Consider an accepted certificate on $M$ with signer set $S$. We say that the vote of a finally honest voter $i\in S$ is \emph{genuine} if $i$ had signed $M$ prior to verification and \emph{misrepresented} otherwise. This includes both a voter who signed a different message and a voter who never signed at all, since in either case the voter is counted as having signed $M$ when it did not. 

We denote by $\Count_g$ the bad event that some accepted certificate misrepresents at least $g$ finally honest votes. $\Count_g$ also includes forged signatures by voters who never committed their signatures, which violates the security of individual signature shares. Theorem~\ref{thm:main} below provides an analysis bounding the probability of this event.

We also denote a slightly broader bad event $\Pair_g$, when at least $g$ finally honest votes are misrepresented in either one of \textbf{two} accepted (possibly conflicting) certificates. The significance of $\Pair_g$ is the following. For a system with $n>3t$, we consider $g=n{-}2t$. In this case, two certificates of size $q=n{-}t$ intersect in more than $g < 2q{-}n{-}t$ honest voters. Hence, the formation of two conflicting certificates implies the bad event $\Pair_g$. Theorem~\ref{thm:agree} below provides an analysis bounding the probability of this event. 

\markpar{Assumptions on the word signature}
We consider two games with the same key distribution, roster and public access to the primitive and commitment hash. Let $\epsilon_{\rm hide}$ and $\epsilon_{\rm auth}$ bound the respective success probabilities. 

\begin{description}
\setlength{\itemsep}{3pt}\setlength{\parskip}{0pt}
\item[Key hiding before signing ($\epsilon_{\rm hide}$).]
The adversary may open voter $i$ to obtain $(sk_i,K_i)$ and may record guesses $(i,K)$ without feedback. It wins if any guess equals $K_i$ while $i$ is still unopened.
\item[Word authentication ($\epsilon_{\rm auth}$).]
Give the adversary all $K_i$, one chosen word signature per voter and up to $t$ adaptive corruptions. It may submit triples $(i,w,\tau)$. It wins if, at a finally honest index, recovery gives a key opening $\vk_i$ and either that key differs from $K_i$ or $w$ had not yet been signed for $i$ at submission. The authentication game captures both the unforgeability of the signed word and the binding of the commitment to $K_i$. Since the verifier checks the recovered key against its commitment, an adversary that produces a word and signature recovering a different key opening the same commitment also wins the game.
\end{description}

\subsection{Honest support}

By a \emph{public query} we mean a call to a word oracle $H_i$ made by the
adversary or during a check, as opposed to the single evaluation
$H_i(K_i,M_i)$ that voter~$i$ makes when it votes.

\begin{theorem}[Honest support]\label{thm:main}
Let $g\ge 1$ and let $Q$ bound the number of public queries, including those
made in checks. Assume fresh independent word oracles. Evaluate the game
errors at the cost of the simulations below, with at most $Q$ guesses or
tested triples. Then
\begin{equation}\label{eq:bound}
 \Pr[\Count_g]\le
 \epsilon_{\rm hide}+\epsilon_{\rm auth}
 +Q\binom{n{-}1}{g{-}1}2^{-bg}.
\end{equation}
Except with this error, every accepted certificate with signer set $S$
contains at least $|S|-f-g+1$ genuine votes.
\end{theorem}

\begin{proof}
We first account for the two game errors. The primitive and commitment hash
are independent of the word oracles and never call them. We count repeated
and failed-check evaluations in $Q$. In the hiding game, we simulate $H$
locally, opening voter $i$ at its first vote or corruption. For every public
query $H_i(K,M)$, including those made during verification, we submit $(i,K)$
as a guess. Any number of voters may be opened, and a later opening does not
invalidate an earlier correct guess.

In the authentication game we know the $K_i$ and can therefore request
signatures on the appropriate words. Each uncorrupted voter is queried at
most once, on its first vote. On corruption, we supply the disclosed signing
state and any cached vote. At the end of each successful verification we
submit the corresponding triples before the next request. Each triple
accounts for at least one public query. Both simulations give the adversary
its real view. It remains to bound the probability that $\Count_g$ occurs and
neither game is won.

\markpar{Tests, survivors and candidates}
We use the terms of Section~\ref{sec:intuition}. Let voter~$i$ cast its vote
on $M_i$ and write $w_i=H_i(K_i,M_i)$ for the word it signs. A public query
$H_i(K_i,D)$ with $D\ne M_i$ that follows this vote is a \emph{test} of $D$ at
voter~$i$, and $D$ \emph{survives} voter~$i$ if the answer is $w_i$. The share
of voter~$i$ then verifies on $D$ as well. If the adversary sends $D$ itself
to a voter, that voter signs $D$ and a certificate on $D$ does not
misrepresent it. We say that $D$ is \emph{burned} at this voter. A message
that is burned at no voter of a set $T$ and survives all of them is a
\emph{candidate} for $T$.

Sample the word oracles lazily. Unless the hiding game is won, no public
query on $H_i(K_i,\cdot)$ precedes the vote of an uncorrupted voter~$i$. The
first test of $D$ at such a voter therefore reads a point that has not been
queried before. Its answer is a fresh uniform word, independent of $w_i$ and
of everything that happened earlier, and it equals $w_i$ with probability
$2^{-b}$. Repeating a test returns the same answer.

Suppose $\Count_g$ occurs and neither game is won. Some accepted certificate
on a message $D$ misrepresents at least $g$ finally honest voters. Let $T$
consist of $g$ of them. Unless the authentication game is won, each of these voters has voted,
and its accepted share recovers $K_i$ and carries $w_i$. None of them signed
$D$. The check tested $D$ at each of them and $D$ survived, so $D$ is a
candidate for $T$.

\markpar{Counting the tests}
Fix a set $T$ of $g$ voters and number the public queries in the order in
which they are made. Let $E_{T,k}$ be the event that
\begin{itemize}
\setlength{\itemsep}{1pt}\setlength{\parskip}{0pt}
\item the $k$-th query is the first test of some message $D$ at any voter of
$T$,
\item no voter of $T$ is corrupted or queried publicly before it votes, and
\item $D$ is a candidate for $T$.
\end{itemize}
When the $k$-th query is made, $D$ has not been tested at any voter of $T$.
For $D$ to become a candidate for $T$, $g$ first tests at distinct voters must each return
the word of that voter, which is fixed before the test. Each of them does so
with probability $2^{-b}$ given everything that precedes it. Writing $I_k$
for the voter addressed by the $k$-th query, we obtain
\[
 \Pr[E_{T,k}]\le 2^{-bg}\,\Pr[I_k\in T].
\]
By the previous paragraph, $\Count_g$ without a game error implies $E_{T,k}$
for some $T$ and $k$. Each voter belongs to exactly $\binom{n{-}1}{g{-}1}$ sets
of size $g$. Hence
\[
 \sum_{k\le Q}\,\sum_{|T|=g}\Pr[E_{T,k}]
 \le 2^{-bg}\sum_{k\le Q}\,\sum_{i=1}^{n}\Pr[I_k=i]\binom{n{-}1}{g{-}1}
 \le Q\binom{n{-}1}{g{-}1}2^{-bg}.
\]
Adding the two game errors gives~\eqref{eq:bound}. Finally, an accepted
certificate lists at least $|S|-f$ finally honest voters. Outside $\Count_g$
it misrepresents at most $g{-}1$ of them.
\end{proof}

\subsection{Agreement}

Honest support alone does not exclude two certificates for different
messages. Two such certificates must together misrepresent every finally
honest voter they share, so one of them misrepresents at least half of
these voters. Counting therefore gives agreement from
Theorem~\ref{thm:main} only when $2(g{-}1)<2q{-}n{-}t$, where we assume $n>3t$ and denote the size of signer sets $q=n{-}t$. The next theorem covers the
whole range.

\begin{theorem}[Agreement]\label{thm:agree}
Let $1\le g\le 2q{-}n{-}t$. Let $Q$ bound the number of public queries, including
those made in checks, plus the number of first votes. Under the assumptions of
Theorem~\ref{thm:main},
\begin{equation}\label{eq:agree}
 \Pr[\Pair]\le
 \epsilon_{\rm hide}+\epsilon_{\rm auth}
 +g\,Q\binom{n{-}1}{g{-}1}2^{-bg}.
\end{equation}
The same bound holds for $\Pr[\Count_g\cup\Pair]$.
\end{theorem}

\begin{proof}
We keep the terminology of the previous proof and assume that neither game
is won. Suppose certificates on $A\ne B$ with signer sets $S_1$ and $S_2$ are
accepted in the same context. At least $|S_1\cap S_2|-f\ge 2q{-}n{-}t\ge g$
finally honest voters are listed in both. Let $T$ consist of $g$ of them.
Each voter of $T$ voted once and both checks used its word. Hence, at every
voter of $T$, each of the two messages was either signed by that voter or
survives it.

For a single certificate, sending a surviving message to a further voter
burns it. This is no longer true for two certificates. If a voter of $T$ signs $B$, its vote is genuine for the
certificate on $B$, and it is $A$ that must survive this voter. We
distinguish two cases.

\markpar{One of the messages was not signed in $T$}
Say no voter of $T$ signed $B$. Then $B$ is a candidate for $T$. This is the
event $E_{T,k}$ of the previous proof for some $k$.

\markpar{Both messages were signed in $T$}
Order the voters of $T$ by the time of their votes. Name the messages so that
the first vote for $A$ precedes the first vote for $B$, and let the $j$-th
voter in this order be the first to sign $A$. Then $1\le j\le g{-}1$. Every
voter of $T$ that did not sign $B$ must be survived by $B$, and every voter
that signed $B$ must be survived by $A$. This requires one test at each voter
of $T$.

Consider the first moment at which $B$ is tested at a voter of $T$ or signed
by a voter of $T$. We call it the \emph{anchor} of $B$. It is a public query
or a first vote, and it addresses a voter of $T$. None of the $g$ required
tests is made before the anchor. Indeed, $B$ has not been tested at any voter
of $T$, and a voter that signs $B$ votes at the anchor or later, so $A$ has
not been tested there. The test required at a voter is determined at the
anchor if the voter has already voted, and at its vote otherwise. It is the
test of $B$ unless the voter signs $B$, in which case it is the test of $A$.
The message $A$ is known by then, since the $j$-th voter votes before any
voter signs $B$. Each required test is the first test of its message at its
voter, and it must return a word that is fixed before the test.

Number the slots, that is, the public queries and first votes, in order. Fix
$T$, $j$ and a slot $k$. Let $F_{T,j,k}$ be the event that
\begin{itemize}
\setlength{\itemsep}{1pt}\setlength{\parskip}{0pt}
\item slot $k$ is the anchor of some message $B$,
\item no voter of $T$ is corrupted or queried publicly before it votes,
\item the $j$-th voter of $T$ votes before any voter of $T$ signs $B$, and
\item all $g$ required tests succeed, where $A$ is the message signed by the
$j$-th voter.
\end{itemize}
As in the previous proof, each required test succeeds with probability
$2^{-b}$ given everything that precedes it. With $I_k$ the voter addressed by
slot $k$,
\[
 \Pr[F_{T,j,k}]\le 2^{-bg}\,\Pr[I_k\in T].
\]

\markpar{Conclusion}
Outside the two game errors, $\Pair$ implies $E_{T,k}$ or $F_{T,j,k}$ for
some $T$, some $j\le g{-}1$ and some $k$. Summing over $T$ and $k$ as before
bounds the first family by $Q\binom{n{-}1}{g{-}1}2^{-bg}$ and the second by
$(g{-}1)\,Q\binom{n{-}1}{g{-}1}2^{-bg}$. This gives~\eqref{eq:agree}. Since the
events $E_{T,k}$ also cover $\Count_g$, the same bound holds for the union.
\end{proof}

\markpar{Remark}
The factor $g$ in~\eqref{eq:agree} comes from the union over $j$. A finer
argument renames the messages after each vote so that the $g$
successful tests fall on a single name. It removes this factor and gives the
bound~\eqref{eq:bound} for $\Pr[\Count_g\cup\Pair]$, with first votes
counted in $Q$. We omit it.


\section{Concrete Parameters}\label{sec:parameters}

We return to the example in Section~\ref{sec:intro}. Taking $n=100$, $q=70$ and $t=30$, we can set $g=2q{-}n{-}t=10$ in Theorems~\ref{thm:main} and~\ref{thm:agree}. The first gives us the lower bound of 31 genuine honest votes. For agreement, the second uses the fact that two
conflicting certificates would have to verify on the shares of the same ten honest voters. In particular, each of these voters signs only once, so both messages would have to give rise to the same signing word for each of the ten voters, unless authentication fails. 

\markpar{Choosing the signing word length} The size of the signing word directly affects the communication cost of Sugar QUASI. We therefore wish to determine how short the signing word can be while retaining the desired security guarantees.

Given a query budget $Q$, we would like to choose the smallest word length $b$ for which the contribution of word matches to~\eqref{eq:bound} is at most $2^{-\kappa}$, i.e., \(Q\binom{n{-}1}{g{-}1}2^{-bg}\leq 2^{-\kappa}\). Thus, it suffices to take
\[
    b\geq\left\lceil \frac{\kappa+\log_2(Q)+\log_2\left(\binom{n{-}1}{g{-}1}\right)}{g} \right\rceil.
\]
In our previous example with $\kappa=128$ and $Q=2^{64}$, we can take $b=24$.

Suppose a signature on a $b$-bit word is $s$ bytes and that $b$ is a multiple of eight. With implicit salting, each voter transmits $s+b/8$ bytes. Including the bitmap, a certificate with $q$ shares is therefore $\lceil n/8\rceil+q(s+b/8)$ bytes. We exclude the message and the roster. In Table~\ref{tab:cost} we fix $s=48$.

\begin{center}
\small
\tabletitle{tab:cost}{Communication costs of \name for different quorum sizes, with $\kappa=128, Q=2^{64}$.}
\begin{tabular}{@{}rrrrrrr@{}}
\toprule
$n$ & $t$ & $g$ & $q$ & $b$ (bits) &
Share size & Multisignature size\\
\midrule
50  & 15 & 5  & 35  & 43 & 54 bytes & 1,897 bytes\\
100 & 30 & 10 & 70  & 24 & 51 bytes & 3,583 bytes\\
200 & 60 & 20 & 140 & 15 & 50 bytes & 7,025 bytes\\
\bottomrule
\end{tabular}
\end{center}

Observe that as the quorum size increases, so does the number $g$ of honest voters whose shares must simultaneously match an alternative message. For a fixed corruption fraction and query budget, we can reduce the length of the signing word while maintaining the same bound on the contribution of word mathces to the overall security error. 

\markpar{Concrete security}
For $Q=2^{64}$ classical oracle calls and first votes in total, the contribution of word matches to~\eqref{eq:bound} is
\[
  2^{64}\binom{99}{9}2^{-240}\approx 2^{{-}135.35}.
\]
In~\eqref{eq:agree} this term is multiplied by $g=10$, which gives about $2^{{-}132.02}$. Theorem~\ref{thm:main} bounds the probability that some certificate misrepresents ten honest votes by the sum of the first term, $\epsilon_{\rm hide}$ and $\epsilon_{\rm auth}$. Theorem~\ref{thm:agree} bounds the probability of either failure by the sum of the second term and the same two errors. For example, correctly guessing the verification key of a single unopened voter suffices to win the hiding game, even though this alone need not violate honest support or agreement. The overall security bound therefore also depends on how the word signature and commitment hash are instantiated and requires estimates for both games. The signature length in Table~\ref{tab:cost} alone does not determine these probabilities.


\section{Discussion and Future Work} \label{sec:discussion}

\name extends the original QUASI approach to a
full-fledged hash-based $(t{+}g)$-of-$n$ multisignature scheme. It removes the
unique-input assumption of original QUASI schemes, allowing a stronger adversary who might submit different
messages for honest voters to sign. Its security guarantee bounds
`misrepresentation' directly: in the presence of up to $t$ corrupt
signers, the probability that a valid multisignature misrepresents
$g$ or more honest signers is negligible. This guarantee applies
to any signer set and requires no quorum intersection. Agreement
between multisignatures is a separate property. For example, two
disjoint groups of $t{+}g$ signers can each produce a valid
multisignature on a different message.

One direction for future work is employing \name under the unique-input assumption. In that setting, \name can improve on
the original QUASI constructions in two ways. First, $t{+}g$ shares suffice
to certify a message without requiring intersecting quorums. Among
these shares, at least $g$ come from honest signers, so at least
one must have signed the certified message except with negligible
probability. This threshold is only $g{-}1$ shares above the $t+1$
required when each voter supplies a full signature. Second, for
some system sizes, \name reduces both the size of
individual shares and the resulting certificate size compared
with deterministic QUASI.

Another direction for future work is Salt QUASI, which reveals the salt
explicitly alongside the share. This removes the need to recover
the salt from the word signature and allows the use of other
compact mechanisms for authenticating short words. An open question
is which word signatures offer the best tradeoff between share size and
verification cost once the explicit salt is included.


\begingroup\small\raggedright
\renewcommand{\refname}{References}

\endgroup

\end{document}